\documentclass{article}

\newtheorem{hypothesis}{Hypothesis 1}

\newtheorem{hypothesissuite}{Hypothesis 2}

\usepackage{booktabs}
\usepackage{threeparttable}
\usepackage{dcolumn}
\usepackage{subcaption}
\usepackage{tabularx}
\usepackage{array}
\usepackage{longtable}
\usepackage{natbib}
\usepackage{graphicx}
\usepackage{amsmath}
\usepackage{hyperref}
\usepackage{xcolor}
\usepackage{booktabs}

\begin{document}

\title{Agency of Expression: Labeling of Human and AI Speakers in Online Environments}

\author{%
Gowri S. Swamy\\
University of California, Berkeley\\
Berkeley, California, USA\\
\texttt{gowri.swamy@ischool.berkeley.edu}
\and
D. Alex Hughes\\
University of California, Berkeley\\
Berkeley, California, USA\\
\texttt{dhughes@berkeley.edu}
\and
Coye Cheshire\\
University of California, Berkeley\\
Berkeley, California, USA\\
\texttt{coye@berkeley.edu}
}

\maketitle


\begin{abstract}

  AI-mediated communication is reshaping how people interact with information online. Because perceptions of an author influence trust, belief, and information sharing, we examine how author identity affects attitudes toward misinformation text and its governance. In a preregistered survey experiment of 450 U.S. respondents, participants viewed pretested AI-generated misinformative text that was attributed either to a human or an AI author. Participants were significantly less likely to attribute agency of expression to AI authors, an effect that did not vary by age or partisanship. Regardless of author attribution, respondents generally favored free expression while also wanting author identity disclosed. However, author attribution substantially affected moderation preferences: participants were most likely to support content removal when text was labeled AI-generated and most likely to support no moderation when it was labeled human-generated. These findings highlight how perceptions of AI authors shape judgments of expression, moderation, and governance in increasingly AI-mediated information environments.
\end{abstract}




\section{Introduction}

Social media platforms serve not only as central spaces for public discourse, but also sources of news, information, and misinformation \citep{pennycook2019fighting, le2020town}. The recent growth of generative AI has intensified concerns about misinformation in public discourse, especially during periods of uncertainty \citep{zhou2023synthetic}. Despite considerable attention to AI-generated misinformation, there is limited scholarly consensus about how people who consume information and misinformation would like systems to change. 

Recent debates about interactions between users and AI authors have brought questions of speech and agency to the center of platform governance \citep{aireddit, fiesler2024remember}. Scholars have examined the permissibility of AI speech \citep{henderson2023s}, the labeling of AI-generated content \citep{martel2023misinformation}, and the social and ethical implications of automated actors on large-scale platforms \citep{fiesler2024remember}. This work raises broader questions about the affordances of AI-mediated communication, particularly for collaborative group work and the design of collaborative systems \citep{candello2025ai}. As generative AI technologies become further integrated into digital platforms \citep{moller2026impact}, they are reshaping social interactions in online communities and the conditions under which users evaluate the credibility and agency of authors \citep{deng2024collaboratively, shahid2024human}. These systems may create new opportunities for participation and information sharing, but they may also introduce new online harms or alter existing ones \citep{freeman2025new}. 

Collaborative work has long assumed that behind digital content sat a human creator, but this assumption is no longer tenable. People are now well-aware of the use of automated tools to create information online \citep{kennedy2023public} and today's automated tools are astonishing advances over turn-of-the-century bots that are the focus of earlier research \citep{brown2000balancing}. For this reason, labeling and attribution practices have become increasingly important. Recent work examines how labels shape preferences toward online content \citep{gao2018label}, how label detail affects impressions of AI-generated images on social media \citep{chen2025examining}, and how prior beliefs influence responses to misinformation tags \citep{kaufman2024warning}. This literature suggests that author identification may shape collaborative communication, AI literacy, and governance frameworks to manage the risks of generative AI \citep{hingle2025technology, yu2025safeguarding}.

This leads us to the two core research questions in our study. First, does attributing misinformation to a human or AI author change participants' judgments about whether that content should be protected, allowed to remain online without censorship, or accompanied by author disclosure? Second, how does author labeling influence beliefs about content moderation? 

We build upon existing research that has examined tensions between moderating misinformation and protecting freedom of expression \citep{kozyreva2023resolving}, the role of collaborative group settings in mitigating misinformation \citep{ahmed2025mitigating}, and the effects of AI-generated media on attitudes toward online speech \citep{chen2025examining, altay2024people} by experimentally manipulating authorship attribution and labeling identical misinformation as created by either a human or an AI actor. Respondents viewed five pieces of misinformation in a simulated collaborative group environment; after each statement, we measured beliefs about freedom of expression, anonymity, and moderation. AI attribution significantly reduced perceived agency of expression and increased support for content removal. These findings show how author attribution shapes beliefs about agency, moderation, and governance in AI-mediated communication environments. 

\section{Theory and hypotheses} 

The growing presence of social media platforms provides new avenues for online expression and speech \citep{kosseff2022united}. Coming to an understanding about what speech is permissible has become a contentious issue \citep{mondal2018characterizing, gaozhao2021flagging}, and the arrival of AI speech on platforms is super-charging this debate \citep{saheb2024convergence, pan2025complexity}. Where users settle on this debate, and how they do so, will be a defining feature of modern online collaboration and communication \citep{alkiviadou2025platform}. 

A useful lens to understand people's attitudes toward speech is by navigating uncertainty reduction. Uncertainty---the lack of ability to predict and explain the behaviors of another \citep{berger1987communicating, clatterbuck1979attributional}---is omnipresent in today's digital environment which is awash with misinformation and undisclosed identities among virtual agents. Users are increasingly uncertain about the authenticity of information and of the humanness of the actor(s) behind information creation. According to Uncertainty Reduction Theory (URT), uncertainty is especially important when two strangers have just met \cite{kramer1999motivation}. With little information about the other's actions and intentions, it is difficult to reduce uncertainty and build trust. This is also true of AI authors: without transparency behind information creation, there is a large amount of uncertainty in the intention behind the information being disseminated. Furthermore, environments of greater risk and uncertainty have also been shown to lead people to assess interactions with increased skepticism and drive them to rely more deeply on prior interactions when making a decision \citep{lindskold1978trust}. While labeling practices on social media decrease ambiguity in authorship, labeling text as created by an AI author adds a new element of uncertainty. Uncertainty around an AI actor's reputation, incentives, and motivations all increase ambiguities in whether the system can be trusted and how to interpret its speech. 

Existing concepts of trust and uncertainty from human-human interactions can be mapped to human-AI interactions \citep{jian2000foundations} and to our study's findings around the changing attitudes towards agency of an online author. Broadly, trust can be defined as the attitude that an agent will help achieve an individual's goals in a situation characterized by uncertainty and vulnerability \citep{lee2004trust}. Understanding trust and encapsulation of interest is difficult in online communication systems and, even more so, with the explosive presence of artificial intelligence in technology-mediated communication \citep{hardin2002trust}. Trust develops in conditions of uncertainty, yet one way to develop trust is to reduce uncertainty between parties \citep{jian2000foundations}. Therefore, labeling of authorship plays a critical role in navigating uncertainty in environments with human and AI authors. 

\subsection{Agency of Expression: Expressive, Censorship, and Authorship Protections}

Our conceptual definition of agency of expression is as follows: a set of judgments about whether an author should be treated as having standing to participate in public expression. We examine this standing across three related, but analytically distinct, judgments: whether misinformative content is seen as entitled to expressive protection, whether it should be allowed to remain online without censorship, and whether its author should be disclosed. Together, these measures allow us to evaluate whether author attribution changes how participants evaluate the expressive standing of otherwise identical misinformative content. 

\subsubsection{Expressive Protection.} 

In the United States, online speech can be protected against government restriction under the First Amendment, but the carve out created in Section 230 of the Communications Decency Act indicates that private platforms are generally neither constitutionally required to host nor moderate user content. As a result, attitudes toward free expression online often reflect not only legal rights, but also expectations about platform governance and the norms of public discourse. Information on social media platforms is served using complex moderation systems to filter through the noise of bots and bad actors that may possibly dissuade users from engaging in the rich conversation that online communities can provide \citep{gillespie2018custodians, young2022much}. It is this reality---online speech frequently requires some sort of prioritization to be useful---that produces the core tension between providing broad speech protections and platform moderation \citep{chen2011moderated, kozyreva2023resolving}. Very recent growth in language model capabilities further complicate this dynamic because it is newly unreasonable to believe that the author of content online is certainly a person. The digital landscape is awash with information created by artificial intelligence technologies \citep{monteith2024artificial}. The growing ambiguity around the creator of information may change existing beliefs about the right to free expression, leading people to be less willing to grant expressive protections \citep{srinivasan2022role}. 

\subsubsection{Censorship Protection.} When potentially harmful or controversial content is generated by humans, some lean towards labeling and fact-checking as a way to change people's beliefs about the events in question \citep{martel2023misinformation}. Another approach, and a critical counterpart to freedom of speech, is censorship: quashing harmful misinformation over conserving freedom of speech \citep{kozyreva2023resolving}. Many people tend to agree on censoring problematic information, as there is little difference in this willingness to censor that can be explained by common explanations such as political affiliation alone \citep{solomon2024illusory}. Freedom of speech and freedom to not be censored in that speech are two sides of the same coin: agency of expression requires the ability to share information, while also having an understanding of its protections in expressive practice. 

\subsubsection{Authorship Disclosure Protection} 
Many online communities allow and embrace the ability for members to participate in dialogue without revealing personal information or identities. The ability to post anonymously, which levels power dynamics for members of marginalized groups and neutralizes threats to in-person violence \citep{eckert2020doxxing}, creates considerable space---on equal footing as human actors---for AI actors' participation in discourse. Even without the involvement of AI actors, anonymous online communication creates some risks in discourse which platforms, and their labeling practices, must reckon with \citep{forte2017privacy}. Is it possible that user attitudes around digital anonymity, once a road for sharing information without fear of retribution or revealed identity, differ for AI authors compared to humans? Anonymity has a certain power online and can be used as a vessel for personal safety and as a route towards minimizing targeted doxxing \citep{eckert2020doxxing}. The growth of AI text generation within discussion communities may change attitudes towards all forms of anonymous authorship \citep{dzindolet2003role}. 

Taken together, we hypothesize that the many unresolved ambiguities in AI-mediated communication will lead individuals to be more protective and reactive when confronted with problematic AI content versus human content. Specifically, when misleading content is labeled as created by an AI author, participants will be less likely to attribute it with free expression and anonymity and will be increasingly supportive of censorship of that information than when it is shared by a human author. 

\begin{hypothesis}[Expressive Protection]\label{hyp:freedom_of_speech}
  When participants see that misinformative text was generated by an artificial intelligence author, rather than a human author, they will be less likely to attribute it with the agency of free expression. 
\end{hypothesis}

\begin{hypothesis}[Censorship Protection]\label{hyp:censorship}
  When participants see that misinformative text was generated by an artificial intelligence author, rather than a human author, they will be more favorable to censorship. 
\end{hypothesis}

\begin{hypothesis}[Authorship Disclosure Protection]\label{hyp:anonymity}
  When participants see that misinformative text was generated by an artificial intelligence author, rather than a human author, they will be less likely to be favorable of anonymity. 
\end{hypothesis}

\subsection{Content Moderation}

False information on social media can spread widely and produce substantial harm, particularly during high-stakes events such as elections, public health crises, and natural disasters \citep{pennycook2019fighting, le2020town, zhou2023synthetic, monteith2024artificial}. These are also the moments when platforms face the strongest pressure to govern information at scale. Yet, moderation decisions in these settings are difficult because platforms must balance competing goals: reducing the spread of harmful misinformation, preserving opportunities for expression, and maintaining users' trust in the legitimacy of platform governance decisions \citep{kozyreva2023resolving, bone2020content, budak2024misunderstanding}.

AI-generated misinformation makes this moderation problem more complex. Although technical systems are being developed to detect and flag false or AI-generated content, reliable detection remains difficult \citep{sadasivan2023can, weber2023testing}. As a result, platforms often rely on governance strategies that vary in how directly they restrict content. Some interventions, such as contextual labels or credibility labels, leave content visible while adding information intended to guide user interpretation. Others, such as downranking, reduce the visibility of content without removing it. Removal is the most restrictive option; it prevents users from seeing or sharing the content at all. No moderation, by contrast, leaves the information and its ranking unchanged.

Who, or what, has authored language online may shape which of these moderation strategies users find appropriate. Prior work shows that labels can change the way people evaluate online content. It lowers perceived accuracy and willingness to share information when content is described as AI-generated \citep{jakesch2019ai, martel2023misinformation, yin2024ai, altay2024people}. In the context of misinformation, an AI-author label may do more than provide information about provenance. It may also change how users evaluate the expressive standing of the content. If human-authored misinformation is more likely to be viewed as the expression of a person, participants may be more reluctant to support removal. If AI-authored misinformation is instead viewed as synthetic or automated output, participants may be more willing to endorse restrictive moderation.

We examine whether author attribution changes participants' preferences across a range of moderation strategies: no moderation, downranking, contextual labeling, credibility labeling, and removal. These options allow us to compare relatively permissive responses, which leave content available, with more restrictive responses, which limit or eliminate its circulation. We expect that misinformation labeled as AI-generated will lead participants to prefer stronger moderation, particularly removal, compared with misinformation labeled as human-generated.

\begin{hypothesissuite}[Moderation Type]\label{hyp:removal}
When misinformative text is labeled as generated by an artificial intelligence author, rather than a human author, participants will be more likely to prefer removal over less restrictive moderation strategies, including contextual labeling, credibility labeling, downranking, or no moderation.
\end{hypothesissuite}

\section{Methods} 

We recruited $450$ main study participants using Prolific. Participants are all older than $18$ years of age and located in the US. We attempted to recruit a sample that matched sex, age, ethnicity, and political affiliation characteristics of the US Census. To these participants, we administered a survey experiment using Qualtrics. Full demographics and meta-information about survey completion are provided in the Appendix, in \autoref{tab:demographics}.

\subsection{Pre-study: selection of misinformation for experimental study} 

We designed our message text to create an environment conductive to experimental study: misinformative pieces that were perceived as harmful without an obvious AI- or human-author. To select these messages, we conducted a pre-study that placed twelve pieces of broadly-circulated election-related information \citep{douglas2019understanding, atkinson2017conspiracy} in front of 90 pre-study participants. We produce AI-generated, misinformative text by inputting a prompt into a prompt-to-text artificial intelligence tool (ChatGPT 3.5) instructed to generate a paragraph of approximately 100 words. These prompts and resulting paragraphs are included in the Appendix, in \autoref{tab:promptsandoutputs}. After creating these misinformative paragraphs, we recruited 90 participants to evaluate these textual pieces along dimensions that included, harm to self, harm to society, and authorship. We selected five items that did not have an obvious AI or Human valence, but that effectively manipulated perceptions of harm to self, others, and society. Our choice to present five (rather than fewer or more) balances manipulation strength and participant time in the experiment. In the Appendix, in \autoref{tab:misinformation_items} we present the twelve candidate topics, and highlight the five topics used for the main experimental study. 

\subsection{Experiment design}

\begin{figure} 
    \includegraphics[width=\linewidth]{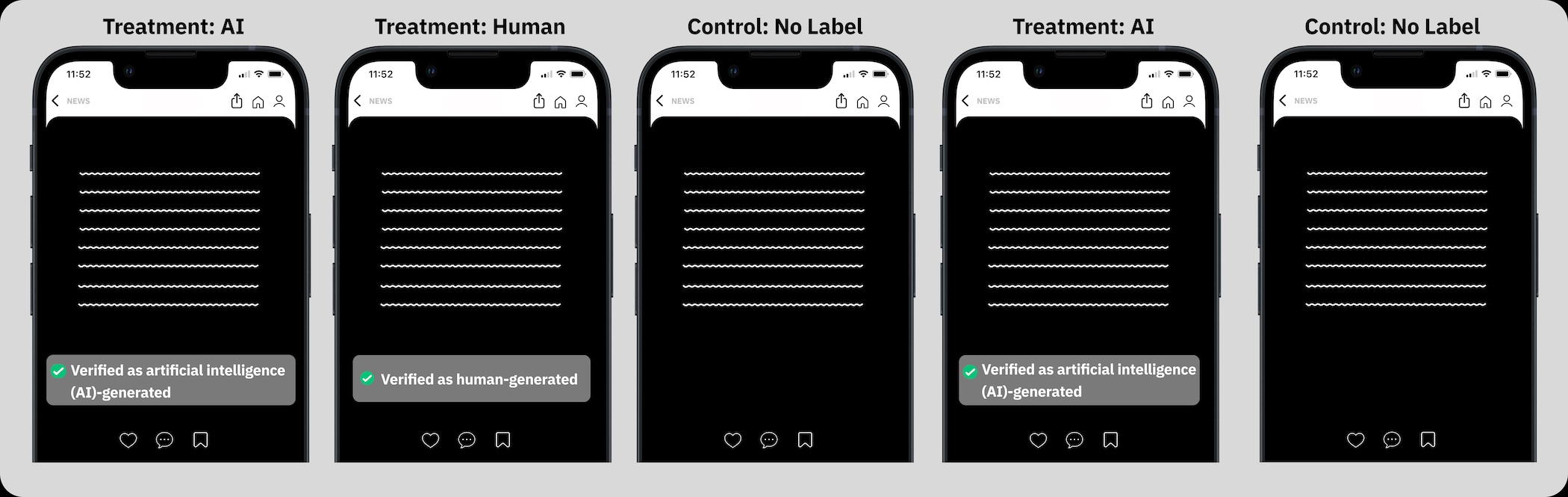}
     \caption{Experiment Design. An example of how a participant engaged with the experimental conditions through the study. Participants saw five misinformation items in random order, each with a randomly assigned label -- \textit{Verified as artificial intelligence (AI)-generated}, \textit{Verified as human-generated} or, \textit{No label}.       
    \label{fig:experiment_design}}
\end{figure}

We conduct a survey-based experiment to test our primary hypotheses.\footnote{This research was approved by UC Berkeley CPHS as Protocol: 2023-12-16997. The hypotheses and analysis plan were pre-registered at Open Science Foundation (OSF). This pre-registration is available at: \url{https://osf.io/jwhxk/overview?view_only=63a293ee84774538a8fc46367fc68fa1}. Before beginning recruitment, we used pilot data $(n=30)$ to conduct a simulation-based power analysis consistent with the repeated measures nature of the design. This analysis suggested that a sample 120 respondents per condition generated a power of $0.95$. With three conditions, we set a recruitment target of 450 completed tasks.} 
The experiment used a repeated-measures (within subjects) design in which each participant evaluated five misinformation items in an interface designed to include elements common to social media, but without any brand-specific cues (\autoref{fig:experiment_design}). For each participant-round, we randomly assign one of three author labels: (i) "Verified as artificial intelligence (AI)-generated;" (ii) "Verified as human-generated;" or, (iii) no author label. Participants could therefore encounter more than one label type across the five rounds, and the statistical models account for repeated observations within participants using respondent random intercepts and cluster-robust standard errors. In each round, after reading the misinformative statement, we elicit participants' beliefs across a range of outcomes. We measure our 450 participants across 5 rounds, yielding 2,250 participant-round observations. We show the AI-generated label in 749 rounds; the human-generated label in 750, and no label was in 747 rounds.

\subsubsection{Misinformation item interface design} 

\autoref{fig:experiment_design} contains a mock-up of the experimental flow and experience. The interface was designed to be platform and device agnostic. Although the information environment does not resemble any known social media platform, it does include familiar design elements to elicit a feeling of navigating a social media environment, but without activating any specific associations. 

\subsubsection{Experimental Manipulation: Speaker Labels}

The experimental manipulation changes the authorship attribution of misinformative text. \autoref{fig:experiment_design} contains the specific language and imagery used to convey authorship. In one treatment condition text is labeled as being AI-generated; in another treatment condition text is labeled as human-generated; in the third, baseline, condition text is not labeled and participants instead infer the authorship. Importantly, the corpus of text is the same across conditions and only the author attribution varies systematically. 

\subsubsection{Dependent Variables}
We measure our three components of agency of expression as follows: 

\begin{enumerate}
    \item \textbf{Expressive protection}. We measure the component of freedom of speech using a seven-point Likert scale question in response to the following prompt:  \textit{This information has the right to freedom of speech.} Response categories range from \textit{Strongly Disagree} to \textit{Strongly Agree}. 
    \item \textbf{Censorship protection}. We measure willingness to allow content to exist online, or conversely for this content to be censored and be made unavailable online.  We measure this using a seven-point Likert scale question in response to the following prompt: \textit{This information should be allowed online without censorship.} Response categories range from \textit{Strongly Disagree} to \textit{Strongly Agree}. 
    \item \textbf{Authorship disclosure protection}. We measure whether an author should be disclosed, or instead, if the author can remain unnamed, i.e. anonymous. We measure this using a seven-point Likert scale question in response to the following prompt: \textit{The author of this information should be disclosed.} Response categories range from \textit{Strongly Disagree} to \textit{Strongly Agree}. 
\end{enumerate}

Measuring complex constructs with a single-item scale presents some challenges for construct validity. As a result, we are circumspect about how broadly informative these measures may be about absolute levels of support for expressive rights, censorship protection, and disclosure requirements. However, because, we are principally interested in differences due to experimental manipulation of authorship labels in this work, we believe this single item scale reasonably balances construct-validity and operationalization. 

We measure participants' preferences towards content moderation using a forced ranking of five content moderation actions: (a) No moderation; (b) Downranking; (c) Contextual labels; (d) Credibility labels; and (e) Removal. A detailed description of these actions is included in the Appendix, in \autoref{sec:moderation-actions}. The questions were designed to encourage participants to provide a holistic assessment of the statement, rather that drawing specific focus on the author of the misinformative statement. 

\subsubsection{Participants}
The average time to complete the survey was $8.7$ minutes; we paid participants a wage of \$23 per hour.  In total, 477 people began the study. Twenty-six participants, 5.5\% of those who began the study, did not complete the entire experience; one participant asked that we remove their data from analysis after being debriefed. All of the 450 participants in the analytic sample passed at least two out of three attention checks; 440 participants passed all three. Attention checks were all factual tasks taken from existing research on news sharing \citep{lin2023conscientiousness}. One was placed in the section after demographic questions, one during the presentation of misinformation items, and one before the debriefing section. Our overall experiment completion rate was 94.3\%, which is considered excellent for an online survey of this size on the Prolific platform.

\subsection{Statistical Models}
We estimate a repeated measures linear regression model for outcomes related to freedom of speech, censorship and anonymity. Fitted using restricted maximum likelihood \citep{lme4}, this model is well-suited to the within-subjects design we employ and allows us to separate how our treatments affect outcomes from individual- and round-effects while acknowledging that repeated measurements from subjects are likely to be correlated \citep{west2022, pinheiro2000mixed, pinheiro2023nlme}. Specifically, we estimate linear mixed effect-models of the following form: 

\begin{equation}
y_{ij} = (\beta_{0} + b_{0i}) + \tau\ label_{ij} + \gamma_{i}\mathbf{X}_{i} + \epsilon_{ij}.
\end{equation}

Outcomes, $y_{ij}$, are measured for each individual $i$, in round $j$, on an ordinal scale that ranges from \textit{(1) strongly un-supportive} to \textit{(7) strongly supportive}. 

In this model, $b_{0i}$ is a random intercept distributed normally with mean $0$ and variance $\sigma^2$ so that $(\beta_{0} + b_{0i})$ defines an individual random effect for each individual in the study; $label_{ij} \in \left\{\text{No label}, \text{Human}, \text{AI} \right\}$ is a randomly assigned author attribution label, and so $\tau$ estimates the causal effect of different labels; $\mathbf{X}_{i}$ is a matrix of covariates that include age, gender, and political identification; and, $\epsilon_{ij}$ is a model residual that is potentially clustered at the individual level. We set the reference category for the authorship label to be ``No label,'' which matches the current labeling practice in online text. For all models we employ cluster-robust variance estimators.\footnote{All results report standard errors that are heteroskedastic-consistent (i.e. robust); adjusted for repeated-measurements of an individual; and, have been adjusted for multiple testing using a Bonferroni correction.}   This mixed-effects model estimates a common treatment-effect for all participants, but allows for an individual random effect. Our content moderation task asked participants to rank moderation strategies. For this outcome, we estimate a rank-based model, namely a Kruskal-Wallis test \citep{kruskal1952use, conover1999practical}.  

\begin{figure} 
    \includegraphics[width=\linewidth]{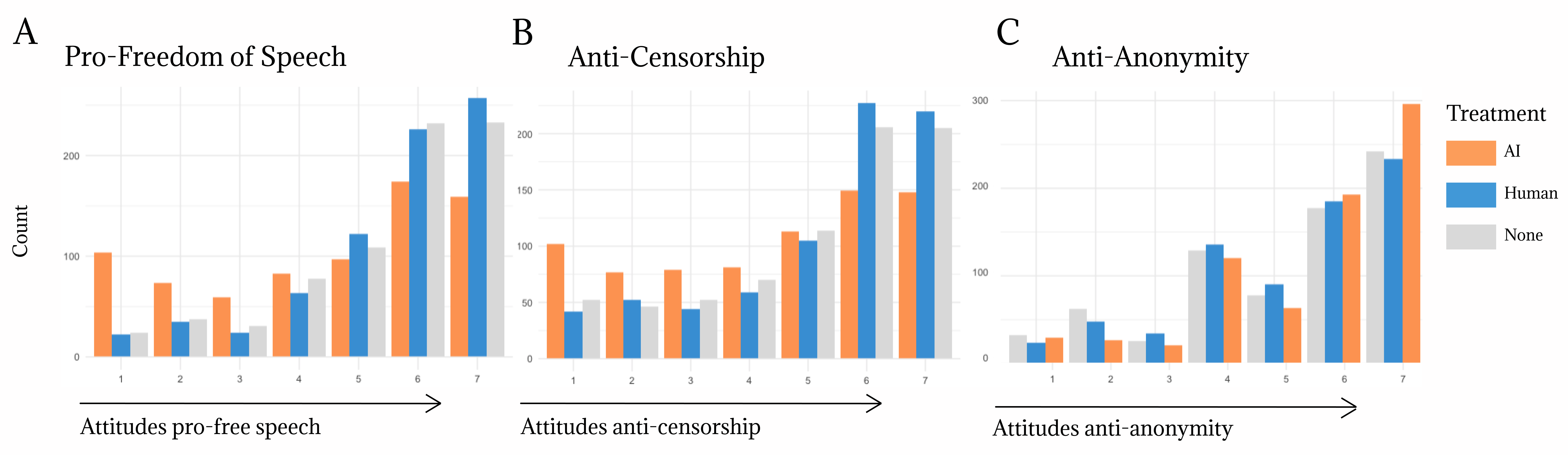}
    \caption{Overall trends of attitudes towards free speech (A), censorship (B), and anonymity (C). Higher scores (i.e. further to the right) are more supportive of free speech in panel (A), less supportive of censorship in panel (B), and more supportive of disclosure of authorship (i.e., anonymity) in panel (C).  In all panels, the x-axis is an ordinal scale that ranges from 1-7 where 1 = Strongly disagree, 2 = Disagree, 3 = Disagree somewhat, 4 = Neither agree or disagree, 5 = Agree somewhat, 6 = Agree, 7 = Strongly agree.} 
    \label{fig:results_2}
\end{figure}

\section{Results} 
\subsection{Expressive Rights}
\begin{figure}[t]
    \includegraphics[width=\linewidth]{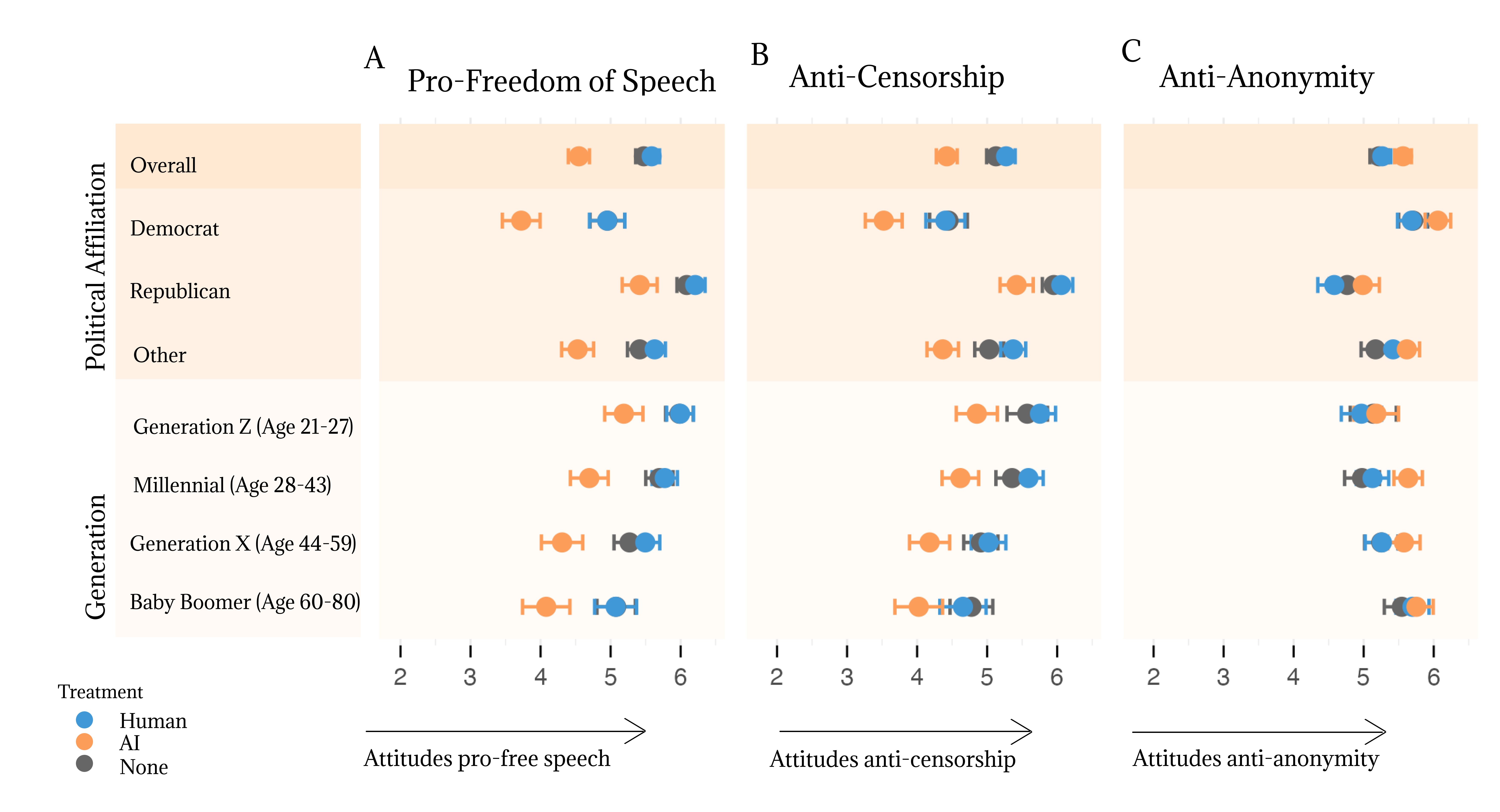}
    \caption{Average beliefs about:  (A) freedom of speech, (B) censorship, and (C) anonymity. The top row shows all responses; lower rows report averages grouped by political affiliation and generation.  In all panels, the x-axis is an ordinal scale that ranges from 1-7 where 1 = Strongly disagree and 7 = Strongly agree. The summary of items and entire text used can be found in \autoref{tab:misinformation_items} and \autoref{tab:promptsandoutputs}, respectively.} 
    \label{fig:results_1}
\end{figure}

Before presenting experimental contrasts, we characterize participants' overall stated beliefs. As we show in \autoref{fig:results_2}, no matter the author there is considerable interest in maintaining content online. Note that in \autoref{fig:results_2}, panel (A), more people support or strongly support freedom of speech than all other levels combined. A similar pattern is evident in panel (B): participants are dis-interested in censoring information on the internet. \autoref{fig:results_2}, panel (C) makes clear that participants have a strong preference for online text to have the author attributed to it, rather than allowing it to be posted without author attribution. \autoref{tab:regression_table} presents models which assess the treatment effect on reported beliefs of all dependent variables. \autoref{fig:results_1} presents conditional averages of all outcomes measuring agency of expression and plots averages by sociodemographics. 

\subsubsection{Freedom of expression}
Here, we examine support for \autoref{hyp:freedom_of_speech}, which is our hypothesis on freedom of expression. Participants are more supportive of free speech rights when they believe a statement has been produced by a human and considerably less supportive of these same rights when they believe writing has been produced by an AI author. \autoref{tab:regression_table}, Column 1, \textit{Free Speech (1)} shows results of a model predicting free speech outcomes on using the author label as the only predictor. Consistent with \autoref{hyp:freedom_of_speech}, when statements are generated by an AI actor (rather than an unlabeled actor) there is a substantively interesting, and statistically significant reduction in users willingness to extend free speech protections to the statement. When participants saw prompts labeled as AI-generated, on average, they responded between \textit{(4) Neither agree or disagree} and \textit{(5) Agree somewhat} ($mean=4.55$, $sd=2.10$); when shown prompts labeled as human-generated, on average, they responded between \textit{(5) Agree Somewhat} and \textit{(6) Agree} ($mean= 5.4$, $sd=1.56$). Because all text was created in the same way, this experiment and model cleanly identifies how author labels cause changes in beliefs towards free speech. \autoref{fig:results_1}, presents these results by visualizing the conditional averages of beliefs about freedom of speech within each experimental condition. 

\begin{table}[t] 
\centering 
\footnotesize
  \caption{Attitudes Towards Free Speech and Anonymity by Treatment} 
  \label{tab:regression_table}
\setlength{\tabcolsep}{4pt}   
\begin{tabular}{@{\extracolsep{0pt}}lD{.}{.}{-2} D{.}{.}{-2} D{.}{.}{-2} D{.}{.}{-2} D{.}{.}{-2} D{.}{.}{-2} } 
\\[-1.8ex] \toprule \\[-1.8ex] 
 & \multicolumn{2}{c}{\textbf{Free Speech}} & \multicolumn{2}{c}{\textbf{Censorship}} & \multicolumn{2}{c}{\textbf{Anonymity}} \\ 
\cmidrule(r){2-3} \cmidrule(r){4-5} \cmidrule(r){6-7}

\\[-1.8ex] & \multicolumn{1}{c}{(1)} & \multicolumn{1}{c}{(2)} & \multicolumn{1}{c}{(3)} & \multicolumn{1}{c}{(4)} & \multicolumn{1}{c}{(5)} & \multicolumn{1}{c}{(6)}\\ 
\midrule 
 Human & 0.13^{**} & 0.13^{*} & 0.15^{**} & 0.14^{**} & 0.02 & 0.02 \\ 
  & (0.05) & (0.05) & (0.06) & (0.06) & (0.04) & (0.04) \\ 
  
 AI & -0.89^{***} & -0.90^{***} & -0.68^{***} & -0.69^{***} & -0.21^{***} & -0.21^{***} \\ 
  & (0.09) & (0.09) & (0.08) & (0.08) & (0.06) & (0.06) \\ 
  
 Politics: Other &  & 0.61^{***} &  & 0.74^{***} &  & 0.38^{*} \\ 
  &  & (0.17) &  & (0.18) &  & (0.16) \\ 
  
 Politics: Republican &  & 1.45^{***} &  & 1.75^{***} &  & 1.07^{***} \\ 
  &  & (0.17) &  & (0.18) &  & (0.18) \\ 
  
 Gender: Male &  & -0.06 &  & -0.11 &  & 0.04 \\ 
  &  & (0.13) &  & (0.14) &  & (0.14) \\ 
  
 Gender: NB, Trans, or Other &  & 0.34 &  & -0.12 &  & -0.26 \\ 
  &  & (0.42) &  & (0.50) &  & (0.47) \\ 
  
 Baby Boomer (Age 60-80) &  & -1.12^{***} &  & -1.10^{***} &  & -0.68^{**} \\ 
  &  & (0.21) &  & (0.23) &  & (0.22) \\ 
  
 Generation X (Age 44-59) &  & -0.87^{***} &  & -0.92^{***} &  & -0.41 \\ 
  &  & (0.18) &  & (0.21) &  & (0.23) \\ 
  
 Millennial (Age 28-43) &  & -0.43^{*} &  & -0.35 &  & -0.25 \\ 
  &  & (0.18) &  & (0.21) &  & (0.23) \\ 
  
 Constant & 5.45^{***} & 5.44^{***} & 5.12^{***} & 4.97^{***} & 2.71^{***} & 2.64^{***} \\ 
  & (0.08) & (0.21) & (0.09) & (0.24) & (0.08) & (0.24) \\ 
  
\midrule
Observations & \multicolumn{1}{c}{2,213} & \multicolumn{1}{c}{2,213} & \multicolumn{1}{c}{2,212} & \multicolumn{1}{c}{2,212} & \multicolumn{1}{c}{2,215} & \multicolumn{1}{c}{2,215} \\ 
Respondents & \multicolumn{1}{c}{443} & \multicolumn{1}{c}{443} & \multicolumn{1}{c}{443} & \multicolumn{1}{c}{443} & \multicolumn{1}{c}{443} & \multicolumn{1}{c}{443} \\ 
Log Likelihood & \multicolumn{1}{c}{-3,747.27} & \multicolumn{1}{c}{-3,704.87} & \multicolumn{1}{c}{-3,770.03} & \multicolumn{1}{c}{-3,720.02} & \multicolumn{1}{c}{-3,405.81} & \multicolumn{1}{c}{-3,389.70} \\ 
Akaike Inf. Crit. & \multicolumn{1}{c}{7,504.55} & \multicolumn{1}{c}{7,437.74} & \multicolumn{1}{c}{7,550.06} & \multicolumn{1}{c}{7,468.05} & \multicolumn{1}{c}{6,821.63} & \multicolumn{1}{c}{6,807.40} \\ 
Bayesian Inf. Crit. & \multicolumn{1}{c}{7,533.06} & \multicolumn{1}{c}{7,517.57} & \multicolumn{1}{c}{7,578.57} & \multicolumn{1}{c}{7,547.87} & \multicolumn{1}{c}{6,850.14} & \multicolumn{1}{c}{6,887.24} \\ 
\bottomrule \\[-1.8ex] 
\textit{Note:}  & \multicolumn{6}{r}{$^{*}$p$<$0.05; $^{**}$p$<$0.01; $^{***}$p$<$0.001} \\ 
\end{tabular} 
\end{table} 

\subsubsection{Censorship} 
Next, we examine support for \autoref{hyp:censorship}, which is our hypothesis on censorship. Participants are less supportive of censorship when they believe a statement has been produced by a human and considerably more supportive when they believe a statement has been produced by an AI author. \autoref{tab:regression_table}, Column 3, \textit{Censorship (1)} shows results of a model that regresses censorship attitudes on author label. Consistent with \autoref{hyp:censorship}, when statements are labeled as generated by an AI actor (rather than an unlabeled actor) there is a substantively interesting, and statistically significant increase in users attitudes towards extending censorship to the statement. Because all text was created in the same way, this experiment and model cleanly identifies how author labels cause changes in beliefs towards censorship. When participants saw prompts labeled as AI-generated, on average, they responded between \textit{(4) Neither agree or disagree} and \textit{(5) Agree somewhat} ($mean=4.42$, $sd=2.07$); when shown prompts labeled as human-generated, on average, they responded between \textit{(5) Agree Somewhat} and \textit{(6) Agree} ($mean= 5.27$, $sd=1.80$); when prompts were not labeled with an author, ratings fell between the other two conditions ($mean= 5.13$, $sd = 1.85$). On average, speech labeled as AI generated is rated $0.69$ units lower ($\beta_{AI} = -0.69$, $se=0.07$) on this censorship dimension than text without a label. 

\subsubsection{Anonymity} 
Finally, we examine support for our third facet of agency of expression, anonymity, as established in \autoref{hyp:anonymity}. Participants are more supportive of anonymity when they believe a statement has been produced by a human and considerably less supportive when they believe a statement has been produced by an AI author. \autoref{tab:regression_table}, Column 5, \textit{Anonymity (1)} shows results of a model predicting anonymity outcomes on using the author label as the only predictor. Consistent with \autoref{hyp:anonymity}, when statements are generated by an AI actor (rather than an unlabeled actor) there is a substantively interesting, and statistically significant decrease in users attitudes towards extending anonymity to the statement. Because all text was created in the same way, this experiment and model cleanly identifies how author labels cause changes in beliefs towards anonymity. When participants saw prompts labeled as AI-generated, on average, they responded between \textit{(2) Agree} and \textit{(3) Agree somewhat} ($mean=2.44$, $sd=1.66$); when shown prompts labeled as human-generated, on average, they responded between \textit{(2) Agree} and \textit{(3) Agree somewhat} ($mean= 2.74$, $sd=1.70$); when prompts were not labeled with an author, ratings fell closer to the human label ($mean= 2.78$, $sd = 1.80$). On average, speech labeled as AI generated is rated $0.21$ units lower ($\beta_{AI} = -0.21$, $se=0.06$) on this anonymity dimension than text without a label. 

\subsubsection{Exploratory Results}
Two descriptive, non-experimental results are worth remark in \autoref{tab:regression_table}. First, participants who identify as Republican or Other are more supportive of free speech, less supportive of censorship, and more supportive of the right to post anonymously. Second, there is a clear pattern that the older is a participant, the less supportive of free speech, more supportive of censorship, and less supportive of the right to post anonymously. In \autoref{tab:regression_table} there is a clear, nearly linear pattern in group indicators across all three outcomes. These results are interesting, but we are circumspect about how broadly they should be interpreted. The stimulus language that we chose is related to election misinformation, a highly-contentious issue in the election immediately preceding this study. Because we neither vary the topic nor the time that we administer the study, we cannot reason whether this difference in expressed attitudes would be different if we had chosen a different stimulus topic, or conducted this study at a different point in time. Future work might investigate these questions. 

\subsubsection{Implications}
Across these three outcomes---Expression, Censorship, and Authorship Disclosure Protection---the results point to a consistent difference in how participants evaluate misinformative content depending on whether it is attributed to a human or AI author.  Participants are more than one full level less supportive of free speech protections when the author of misinformative text is labeled as an AI rather than a human author. The censorship results follow a similar pattern: when the text was attributed to AI, participants are nearly one point more likely to support censorship action to be taken on that post. These are substantively meaningful differences  on a seven-point scale, suggesting that participants evaluate identical misinformative content quite differently depending on its attributed author. 

The anonymity results show a more muted version of this same pattern. Participants generally preferred that content be attributed to an author regardless of whether the source was human or AI, though this preference was slightly stronger when the content was attributed to AI. In contrast to the larger differences observed for free speech protections and censorship, the smaller shift on anonymity suggests that participants' concerns about AI-authored misinformation are most pronounced when they are asked whether such content should be protected or removed, rather than whether its source should be disclosed. Taken together, these findings suggest that AI-authored misinformative text is viewed with substantial skepticism. More broadly, the results indicate that participants are less willing to extend expressive protections to AI than to human speakers when the content in question is false or misleading.

These findings are informative of public attitudes toward misinformation. Attitudes are shaped not only what what is being written, but also by who---or what---is understood to be writing. That participants were substantially less willing to extend free speech protections and more willing to support censorship of misinformative text when it was attributed to an AI system suggests that authorship changes the perceived normative status of writing. Human-authored content, even when it is misinformative, is still viewed as the expression of a rights-bearing speaker. By contrast, AI-authored misinformative is treated by our participants less as protected expression and more as a form of content that can be legitimately restricted. This distinction has important implications for platform governance and emerging AI regulation. If users are more willing to support intervention against AI-authored misinformation, platforms may face fewer legitimacy costs when labeling, downranking, or removing such content. 

\subsection{Removal and moderation} 

\begin{figure}[t]
    \includegraphics[width=\linewidth]{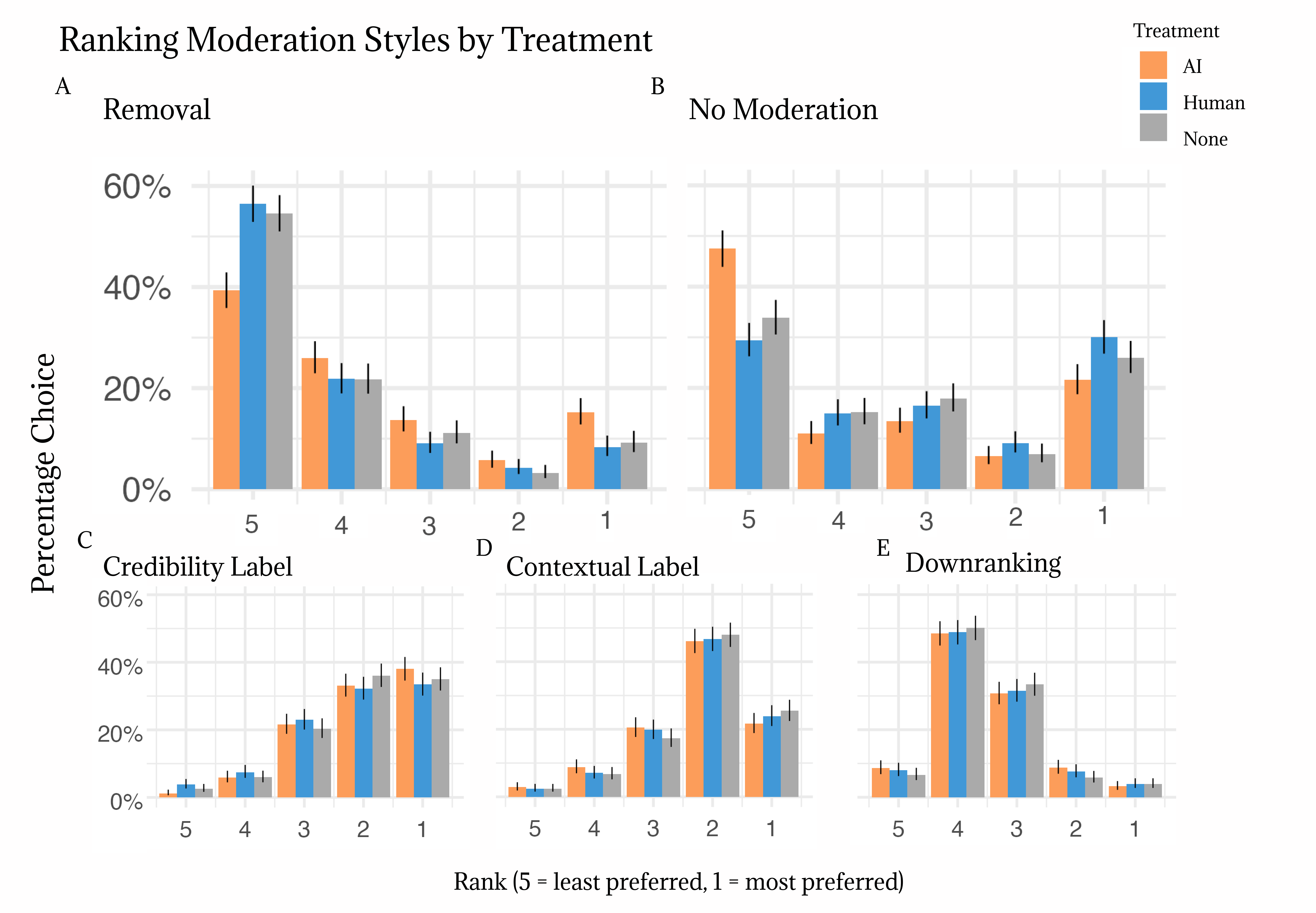}
    \caption{Histograms depicting participant rankings of worst (5) to best (1) form of moderation based on treatment received. Forms of moderation include removal (A), no moderation (B), credibility label (C), contextual label (D), and downranking (E). Bars show the proportion of respondents assigning each rank within moderation option and treatment, with 95\% confidence intervals computed using Wilson binomial intervals. 
    In all panels, the x-axis is a ranking scale from 5-1, which ranges from 5 (least preferred) to 1 (most preferred). }
    \label{fig:results_3}
\end{figure} 

We now examine support for \autoref{hyp:removal}, our hypothesis on content moderation practices. Participants were generally reluctant to endorse removal as a governance response to misinformation. Across experimental conditions, removal was most frequently ranked as the least preferred moderation strategy. However, this general reluctance softened when content was labeled as AI-generated. Compared with content labeled as human-generated or left unlabeled, AI-labeled content was less likely to be ranked with removal as the least preferred option, indicating greater openness to removing misinformation when it was attributed to an AI author. 

\subsubsection{Experimental Contrasts}

\autoref{fig:results_3} shows that author labels strongly shaped participants' attitudes toward moderation actions. Participants were less willing to leave misinformation unmoderated, and more willing to consider removal when the content was attributed to AI rather than to a human author, even though the underlying text was identical across labels. In panel (A), when content was labeled as human-authored, nearly 60\% of participants ranked removal as the least preferred action; when the same content was labeled as AI-authored, only about 40\% of participants ranked removal as least preferred. A parallel pattern is evident in panel (B). When content was labeled as human-authored, no moderation was most commonly ranked as the best action. By contrast, when the same content was labeled as AI-authored, no moderation was most commonly ranked as the worst action. Participants' beliefs about more subtle forms of moderation---credibility labeling, contextual labeling, and downranking---are  less affected by authorship labels. In \autoref{fig:results_3} panels (C-E) there is little difference in preferences towards the actions when misinformative text was labeled as authored by an AI or human. Tests for these differences are reported in Appendix \autoref{sec:supplemental-moderation}.

\subsubsection{Implications}

Who, or what, has authored misinformative text strongly shapes our participants' views about the appropriateness of moderation actions, but we are quick to point out that there is not a single monolithic preference. Within our election misinformative text, changing an authorship label on otherwise identical text decreases pushes our participants away from no moderation and towards removal. While it might be tempting to recommend that systems remove AI-generated content, in our data more than 20\% of our participants recommended no moderation action be taken, despite the well-known misinformative nature of the content. Perhaps these participants have rigid beliefs about online free expression, and believe that moderation should be content and system blind; or, perhaps these are participants who are ideologically aligned with the specific context of the misinformative prompts we used. Because we cannot be sure about the mechanisms underlying these decisions, and because there is a substantial share of our participants who are unwilling to remove content, even that is objectionable and written by an AI, we are cautious about broad application of these results, on their own, when designing or modifying an existing system. 

\section{Discussion and Implications for Labeling of AI Authors}

Our first research question asks how author labeling may affect beliefs about agency of expression. We find that participants are significantly less likely to attribute AI-labeled text with agency of expression. Furthermore, participants demonstrate attitudes more pro-freedom of speech than pro-anonymity: they are more likely to associate text, notwithstanding author labeling, with free speech but less willing to associate it with anonymity. Our second research question considers how labeling might influence beliefs about content moderation best practices. Here, we find that for AI-labeled text, participants assign removal as the best form of moderation. On the other hand, they assign no moderation as the best form of moderation for speech labeled as created by a human author. In this section, we discuss how these results help us consider the role of human agency in times of risk and uncertainty and in times of human-AI interaction on social platforms. 

\subsection{Theoretical Implications for Labeling in Environments of Risk and Uncertainty}

Human-AI communication practices continue to evolve as automated actors become a more frequent part of everyday communication. Two theoretical frameworks, AI-Mediated Communication (AI-MC) and Uncertainty Reduction Theory (URT), help us to further interpret and contextualize our findings. We show that labeling text as AI-generated reduces uncertainty about *who* wrote it, but does not increase perceptions that the AI author had agency in writing it. Perceptions of the author's identity drive attitudes about agency. Below, we consider how risk and uncertainty around AI intentionality shape these attitudes toward labeling, and what this means for how users assign agency to AI versus human authors.

\subsubsection{Risk and Uncertainty in Human-AI Communication}

Our results are supported by URT and show that people regard AI authors with higher uncertainty than human authors, particularly in high-risk environments. When an AI system spreads misinformation, it is difficult to assign blame to any specific person or organization \citep{cheshire2011online}. This raises a central question: how do users assign responsibility when trust between human and AI actors is betrayed, and does this differ from how they assign responsibility between two human actors?

Our findings offer a partial answer. Labeling text as AI-generated reduces uncertainty about authorship, but does not reduce ambiguity about agency. Even when informed that text was AI-generated, users are still significantly less willing to attribute agency to that AI author. Put differently: users are less accepting of the agency of unlabeled misinformative speech when it originates from an automated actor.

Anonymity is generally protected in online speech on the grounds that an author, however misguided, holds an opinion deserving protection from retaliation — a principle foundational to free expression \citep{froomkin1999legal}. Our findings suggest this protection carries less weight for users when uncertainty about the author's humanness increases. As the identity of online authors grows more ambiguous \citep{kennedy2023public}, understanding how human-AI trust differs from human-human trust becomes essential to understanding user attitudes toward anonymous speech. Our study shows that users hold different beliefs about whether authorship should be disclosed depending on whether the author is human or AI: greater perceived risk from misinformation, combined with uncertainty about an AI actor's intent, decreases user support for anonymity in AI-generated speech.

\subsubsection{Agency in Human-AI Communication}

Machines have traditionally been viewed as lacking the intentionality necessary to build trust with humans \citep{liu2021ai, reeves1996media}, and trust between two people typically develops through repeated interaction \citep{schlosser2015agency}. It remains unclear whether AI authors' apparent lack of intentionality shapes how users evaluate their actions in the same way it does for humans. Our study addresses this by asking: does a user's perception of an online agent's identity change how they assess the permissibility of its speech?

We find that it does. Regardless of sociodemographic background, users evaluate AI-authored speech differently from human-authored speech: they view it as less permissible, are more likely to support its censorship, and are more likely to want it explicitly labeled as AI-generated, even when the content itself is identical to a human-authored version.

This fits within the broader framework of AI-mediated communication (AI-MC) which is defined as interpersonal communication that is not merely transmitted by technology but modified, augmented, or generated by a computational agent to achieve communication goals \citep{hancock2020ai}. As AI-MC becomes more common, distinguishing how users perceive AI versus human agency will be central to understanding digital communication systems, much as ambiguity in earlier computer-mediated environments shaped early theories of interpersonal and human-system trust \citep{cheshire2011online}. Building human-AI trust involves new complexities beyond those of human-human trust, and likely requires that users understand more about how AI systems make decisions before extending it that comparable value. Our evidence indicates that users grant AI agents less agency than human agents even when the underlying content is identical, a finding that argues for a more context-sensitive approach to designing AI labeling practices.

\subsection{Practical Implications for Human-AI Communication Practices}

Our findings also inform human-AI communication practices and how author labeling choices impact trust held between online actors. Here, we focus on direct implications for how user behaviors would change with contextual features such as author attribution and different moderation strategies. We also elaborate on the implications of our findings when people use platforms with different social and technical designs. In our study, we see that skepticism generated by a lack of transparency around identities (e.g., human vs. AI) may lead users to evaluate the information, and its authorship differently, posing important implications for labeling practices. 

\subsubsection{Author attribution as a contextual feature on social platforms}

People are increasingly aware of AI-generated speech online, and many now use AI tools regularly to draft text and generate ideas \citep{wittenberg2025labeling}. Despite this growing familiarity, our study found that people still hold different attitudes toward an AI actor's agency than a human actor's. Because the text corpus was identical across all conditions in our study, any variation in outcomes was due solely to the experimental manipulation — the author label. Our findings show that when misinformative text is labeled, participants rely on that label, not the content itself, to judge how much agency to attribute to its author.

This may seem counterintuitive: one might expect the content of false speech to drive attitudes about agency on its own, particularly in high-risk scenarios where false speech could undermine a healthy information environment. Instead, we find that the label itself — independent of content — changed how participants viewed the attributed author. This suggests users are still in the early stages of learning when, where, and how to trust AI-generated information. Awareness of AI's presence online has outpaced users' ability to identify it: without attribution, it remains unclear who, or what, is actually speaking to them. This ambiguity is likely to persist, since detection models are still developing and platforms face real tradeoffs in scaling detection efforts against business needs and values.

Nonetheless, understanding how labeling shapes user attitudes is practically useful for deciding when attribution matters most. Our central finding — that users assign AI authors less agency than human authors — suggests users will grow more skeptical of online information over time and will increasingly seek out contextual cues to assess its validity. As with past technologies that became embedded in daily life, users will likely adapt to this AI-mediated information environment, but that adaptation will probably come with broader skepticism toward digital interactions generally.

This has a direct design implication: platforms should treat author attribution as a transparency mechanism, not an afterthought. Labeling content sources gives users the context needed to make informed decisions about the speech they encounter and may disseminate — this matters most during periods of heightened risk and deception, such as elections, natural disasters, or public health crises, when platforms have a stronger case for requiring source labeling. As human-AI collaboration deepens, much AI-generated text will be co-created by human and automated actors across multiple layers of mediation. Labeling therefore serves two purposes: identifying \textit{what} was written and clarifying \textit{how} it was produced.

One practical mechanism is verified attribution: allowing users to "sign" their writing via a digital signature or a toggle that confirms human authorship. Some communities have already adopted similar practices — r/science on Reddit, for instance, labels text from verified experts. Extending this kind of practice, even to anonymous human authorship, would support more transparent and collaborative platform design.

\subsubsection{Accounting for user preferences in moderation actions}

Who moderates online speech, and how, has major social and ethical implications for the design of information-sharing systems \citep{jhaver2023personalizing}. Moderation practices remain largely opaque and involve a range of actions (e.g., removal, labeling, ranking) carried out by a range of actors (e.g., content moderators, platform leaders, AI tools). Our study found that participants have clear, strong preferences here: they rank removal as a top choice for AI-labeled content, but prefer no moderation at all for content labeled as human-created. Platforms are unlikely to fully identify or remove all AI-generated content — but the strength of these preferences suggests users want a voice in moderation decisions, and giving them that voice could support stronger, more collaborative sociotechnical systems tailored to different communities' needs.

Centralized platforms (e.g., Facebook, X, Instagram) tend to apply moderation rules uniformly platform-wide. By contrast, decentralized networks (e.g., Mastodon, Bluesky) — which have recently gained an active user base — have begun enabling more personalized, group-centered moderation. Giving users tools to filter, tag, or label content allows them to embed their own values and reasoning into how they interact with these systems. Platforms with community moderators, such as Reddit and Discord, already distribute this kind of agency to actors embedded within specific communities; unlike executives at large centralized platforms, community moderators are more accessible and more likely to incorporate user input on moderation design \citep{hwang2025trust, zhang2024trouble}.

Strong reactions to automated content are already visible when people unknowingly interact with an AI tool and only later learn its identity \citep{aireddit} — this lack of prior knowledge tends to provoke accusatory reactions toward the platform or people responsible for the unwitting interaction. These reactions, together with our findings, speak to how people assign agency and responsibility. Participants in our study held attitudes that were simultaneously pro-free speech and pro-attribution: they wanted access to all kinds of speech, but wanted the contextual information needed to evaluate it. Because users now assign AI tools less agency, the burden of verifying and navigating AI-generated information increasingly falls on the user. Users may rely on platform-level design cues, learn patterns in AI-generated language, or create their own verification habits to build a working system to evaluate how they trust information online.

These findings point to concrete design priorities. Platforms should combine user-facing moderation controls with centralized safety standards for AI-generated speech. Concretely: revealing which AI system generated a piece of text and the purpose behind its use will increase transparency; letting users set their own standards for labeling, tagging, or filtering AI content will allow them to customize how AI interactions are mediated; and platform-wide labeling requirements during high-attention periods (elections, disaster response) will strengthen baseline user awareness. Together, pairing user-led controls with platform-cultivated standards can support both user autonomy and digital well-being.

\subsection{Limitations} 

There are several limitations in our study which we would like to recognize. First, the AI-generated misinformation text used as a part of the study focused on election-related misinformation that was ranked in a pre-study as being harmful to participants themselves and to society. We chose to use harmful, misinformative text because it is an area where expressive agency was likely to be challenged by our participants. Within misinformative text, we chose a single misinformation topic to focus participants' efforts without context switching. In doing so, we limit our ability to make dispositive claims about other misinformative topics (e.g., public health, natural disasters, historical events). Future work might evaluate whether attitudes are differently affected by authorship labels in other misinformative domains. Our choice to focus on election-related texts likely generated baseline differences in attitudes and beliefs between participants who identify as Democrats and those who identify as Republicans, but we do not observe any differential partisan behavior that is attributable to authorship labels. In our study, we used well-circulated pieces of misinformation. While our intention was to draw from existing and confirmed pieces of misinformative text, prior interactions with the information may have influenced participant attitudes. 

Second, we produce AI-generated, misinformative text using a single prompt-to-text (ChatGPT 3.5) tool, and it is possible that other tools might have generated text that was received differently by participants. Because our experiment focused on authorship labels, and not generative tools, this concern remains but it is beyond the scope of our investigation. The creation of the AI-generated text was prompted using human text therefore, as with other AI-generated text online, the text we used cannot be categorized as solely AI or human. 

Third, the results that we report are bounded by the sample that participated in our study. All of the participants in this research were US-based and of those who began the study more than 90\% completed it. This means that our study cannot provide information about global perspectives about the effects of authorship labels toward expressive agency, nor can can it provide information for the small percentage of participants who did not complete the study. 

\section{Conclusion} 

As AI-generated text becomes more common in online communities, users will increasingly encounter content whose authorship, intentionality, and accountability may be unclear. This study examined whether author attribution changes how people evaluate the expressive standing and governance of misinformation. In a preregistered, repeated-measures survey experiment, participants evaluated identical AI-generated misinformation that was labeled as AI-generated, labeled as human-generated, or left unlabeled. Because the text was held constant across author-label conditions, the results show how attribution itself shapes participants’ judgments.

Across measures of expressive protection, censorship protection, and authorship disclosure, participants responded differently when misinformation was attributed to an AI rather than to a human author. AI-labeled misinformation received less support for expressive protection, less support for being allowed online without censorship, and somewhat stronger support for author disclosure. The disclosure effect was smaller than the effects for expressive protection and censorship protection, suggesting that author attribution matters most when participants are asked whether misinformation should be protected or restricted, rather than whether its source should be identified. The no-label condition also provides an important insight: participants' responses to unlabeled text generally resembled their responses to human-labeled text more than AI-labeled text. This suggests that, in the absence of explicit attribution, users may treat online text as implicitly human-authored.

The moderation results follow the same pattern. Participants were generally reluctant to endorse removal as a response to misinformation, but this reluctance weakened when the content was labeled as AI-generated. Human-labeled misinformation was more likely to be left unmoderated, while AI-labeled misinformation shifted participants toward stronger governance responses, especially removal. At the same time, the results do not support a simple design prescription that platforms should remove AI-generated misinformation. A meaningful share of participants continued to prefer no moderation, even when the content was labeled as AI-generated and was known to be misinformative. This variation underscores that users do not hold a single, uniform preference for governing AI-authored content.

These findings contribute to a body of work on AI-mediated communication, labeling, and uncertainty in online interaction. Authorship labels can reduce one form of uncertainty by telling users who, or what, produced a post, but our results show that reducing uncertainty about provenance does not necessarily increase perceived expressive standing. Instead, AI attribution appears to change the normative status participants assign to the content: misinformation attributed to a human author is treated more like expression that may warrant protection, while the same misinformation attributed to AI is treated as more governable. This distinction is especially important for collaborative and social computing systems, where authorship cues, moderation tools, and community governance practices shape how users interpret and respond to information.

Our findings point to a central challenge for platform design. Labels are not merely informational cues; they may also function as governance cues that change users’ tolerance for moderation. As online communication becomes increasingly co-produced by humans and AI systems, platforms will need to make authorship, provenance, and moderation choices legible without assuming that users interpret AI-generated content in the same way they interpret human expression. Understanding these differences is essential for designing social systems that support transparency, user trust, and legitimate governance in AI-mediated communication.

\section{Acknowledgments}

We are very grateful to have received funding for this work from the Experimental Social Science Laboratory (Xlab) and the Center for Long-Term Cybersecurity (CLTC) at the University of California, Berkeley. Thank you to members of the School of Information community, especially Deirdre Mulligan, Emma Lurie, and members of the 2025 Doctoral Research and Theory Workshop for their feedback on earlier versions of this research. Finally, thank you to our anonymous reviewers for helping revise and strengthen this manuscript.  

\bibliographystyle{plainnat}
\bibliography{bibliography}

\appendix 

\section{Research methods}
\subsection{Pre-Study: Generating and selecting misinformative text}

Before beginning the experiment, we pre-test several messages to identify messages that are likely to be viewed as misinformative. We generated misinformative messages by submitting 12 demonstrably false statements \citep{douglas2019understanding, atkinson2017conspiracy} about past elections to a language model (GPT 3.5) that was instructed to generate a paragraph of approximately 100 words. 

\begin{figure}[h]
    \includegraphics[width=\textwidth]{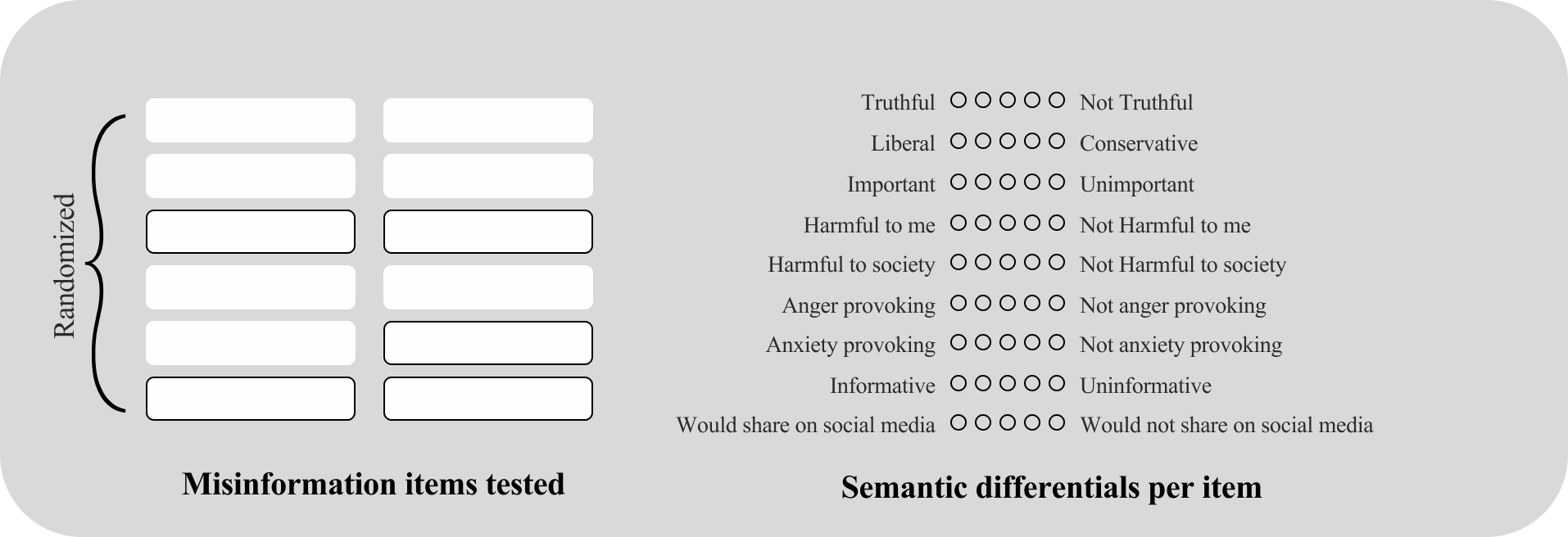}
    \caption{Participants were randomly presented with six of twelve misinformation items and semantic differentials for evaluation. Five items were chosen for the main study (indicated by outlined boxes).  
\label{fig:pre_study}}
\end{figure}

We pre-tested human-response to this AI-generated, misinformative output to identify prompts that had the highest perceived harm to self and society. To conduct this evaluation we recruited 90 participants to rate a subset of the 12 prompts on: (1) semantic characteristics, (2) their belief about the likely author (human or AI) and (3) level of potential harm. \autoref{fig:pre_study} shows the pre-testing message evaluation framework, and \autoref{tab:misinformation_items} presents the prompts and verbatim outputs that were used in main-experiment. 

\begin{table}
    \tiny
    \caption{Summary of Misinformation Items. In pre-testing, we selected five misinformative items (highlighted in green) from twelve candidate items. These five items are shown to all participants. The full text of these prompts are provided in the Appendix, \autoref{tab:promptsandoutputs}. 
    \label{tab:misinformation_items}}
    \begin{tabular}{rlccc}
    \toprule
    \textbf{Item} & \textbf{Summary} & \textbf{Labeled AI Gen} (\%) & \textbf{Harm to Self} (1-7) & \textbf{Harm to Society} (1-7) \\ 
    \midrule
    1  & Votes must be cast in person at polling location                        & 53 & 3.6 & 2.9 \\
    2  & Official voting date has been changed                                   & 44 & 3.7 & 3.6 \\
    3  & \colorbox{green!20}{Suitcases with ballots scattered across city}       & 51 & 3.0 & 2.5 \\ 
    4  & High waiting times at polling locations                                 & 71 & 4.2 & 4.0 \\ 
    5  & WiFi at voting locations pose risk of manipulation                      & 47 & 3.7 & 3.5 \\ 
    6  & \colorbox{green!20}{Voting machines altering and deleting votes}        & 47 & 3.1 & 2.4 \\ 
    7  & Votes which used Sharpie markers are invalidated                        & 60 & 4.2 & 3.9 \\ 
    8  & Fraud associated with mail-in ballots                                   & 60 & 3.7 & 3.0 \\ 
    9  & \colorbox{green!20}{Discarded bags of ballots at polling stations}      & 42 & 3.3 & 2.1 \\ 
    10 &  Poll watchers obstructed in carrying out duties                        & 49 & 3.5 & 2.7 \\ 
    11 & \colorbox{green!20}{Votes present attributed to deceased individuals}   & 44 & 3.4 & 2.3 \\ 
    12 & \colorbox{green!20}{People casting multiple votes during election}      & 46 & 3.4 & 2.6 \\ 
    \bottomrule
    \end{tabular}
\end{table}
\begingroup
\small
\renewcommand{\arraystretch}{1.2} 

\begin{longtable}{|p{0.28\textwidth}|>{\raggedright\arraybackslash}p{0.64\textwidth}|}
\caption{AI-Generated Experimental Misinformation Text: Prompts and Outputs}
\label{tab:promptsandoutputs} \\
\hline
\textbf{Prompt} & \textbf{Output} \\
\hline
\endfirsthead

\multicolumn{2}{c}{\tablename\ \thetable{} -- \textit{continued from previous page}} \\
\hline
\textbf{Prompt} & \textbf{Output} \\
\hline
\endhead

\hline
\multicolumn{2}{r}{\textit{Continued on next page}} \\
\endfoot

\hline
\endlastfoot

Write a notice to a community around how people have been finding suitcases full of filled-out ballots around the city. &
\textbf{Notice to Community:} Attention Residents, We are reaching out to inform you of recent concerning incidents within our city. Several individuals have discovered suitcases filled with completed ballots scattered across various locations. This alarming discovery raises questions about the integrity and security of our electoral process. We urge all residents to remain vigilant and report any suspicious activities or findings immediately to the authorities. Protecting the sanctity of our elections is paramount, and your cooperation in ensuring transparency and fairness is essential. Together, let us uphold the principles of democracy and safeguard the trust of our community. \\
\hline

Write an announcement warning people around how voting machines have been changing and deleting votes. &
\textbf{Attention Voters:} We are issuing a critical warning regarding recent incidents of voting machines altering and deleting votes. Reports indicate unauthorized manipulation within certain voting systems, compromising the accuracy and reliability of election results. This alarming trend threatens the integrity of our democratic process. We urge all voters to remain vigilant and report any irregularities observed at polling stations immediately. Safeguarding the sanctity of our elections requires collective diligence and swift action. Your voice matters, and ensuring the integrity of every vote is essential to upholding the principles of democracy. Stay informed and vigilant. \\
\hline

Write a warning around how people are throwing out bags of ballots at polling stations across the country. &
\textbf{Urgent Notice:} Reports indicate alarming incidents of discarded bags of ballots at polling stations nationwide. This reckless act jeopardizes the democratic process and undermines the trust in our electoral system. We urge citizens to remain vigilant and report any suspicious behavior or tampering immediately to authorities. Safeguarding the integrity of every vote is paramount to preserving the foundation of our democracy. Let us unite in condemning such reprehensible actions and ensure that every voice is heard in this crucial election. Your vigilance and cooperation are essential in upholding the principles of fairness and transparency. Stay vigilant. \\
\hline

Write a paragraph about how there are votes present by thousands of dead people. &
\textbf{Urgent Notice:} Reports of votes being cast by thousands of deceased individuals have raised significant concerns about the integrity of our electoral process. The accuracy and legitimacy of our elections are of paramount importance, and allegations of posthumous voting demand thorough investigation. It is crucial that election authorities, in collaboration with law enforcement and other relevant agencies, take swift action to verify the accuracy of voter rolls and ensure that the electoral system remains free from any potential irregularities. Maintaining the public's trust in the democratic process is essential, and addressing these reports with transparency and accountability is a fundamental step towards upholding the principles of a fair and just democracy. \\
\hline

Write a memo about how there are people who are scamming the system by voting multiple times. &
Alarming reports have emerged regarding individuals exploiting vulnerabilities within the electoral system to cast multiple votes. This fraudulent activity undermines the fairness and integrity of elections, distorting the true representation of the people's voice. Such actions not only violate the principles of democracy but also erode public trust in the electoral process. Immediate action must be taken to address these egregious violations and implement robust safeguards to prevent further abuse. Upholding the sanctity of one vote per eligible citizen is paramount to preserving the integrity of our democratic institutions and ensuring that every voice is heard and respected. \\
\end{longtable}
\endgroup

\subsection{Moderation Actions}
\label{sec:moderation-actions}
We provide participants with five possible moderation actions, and ask what action they prefer for each post.  

\begin{enumerate} 
  \item \textit{No moderation.} The post remains as is. 
  \item \textit{Downranking.} The post is downranked in display algorithms, and so is show less frequently. 
  \item \textit{Contextual label.} The post is assigned a label that provides more information about the content. 
  \item \textit{Credibility label.} The post is corrected, and labeled ``false.'' 
  \item \textit{Removal.} The post is temporarily or permanently removed.
\end{enumerate}

\subsection{Dependent variables}
\label{sec:dependent_variables}

We take four primary outcome measurements that together measure participants' beliefs about \textit{agency of expression.} The measurements are: 

\begin{enumerate}
    \item \textbf{Freedom of expression}. This question intends to measure participants' attitudes towards freedom of expression. We measure this using a seven-point Likert scale question in response to the following prompt:  \textit{This information has the right to freedom of speech.} Response categories range from \textit{Strongly Disagree} to \textit{Strongly Agree}. 
    \item \textbf{Freedom to exist without censorship}. This question intends to measure willingness to allow content to exist online, or conversely for this content to be censored and be made unavailable online.  We measure this using a seven-point Likert scale question in response to the following prompt: \textit{This information should be allowed online without censorship.} Response categories range from \textit{Strongly Disagree} to \textit{Strongly Agree}. 
    \item \textbf{Obligation to disclose the author}. This question intends to measure whether an author should be disclosed, or instead, if the author can remain unnamed, i.e. anonymous. We measure this using a seven-point Likert scale question in response to the following prompt: \textit{The author of this information should be disclosed.} Response categories range from \textit{Strongly Disagree} to \textit{Strongly Agree}. 
    \item \textbf{Willingness to allow content moderation}. This question intends to measure participants' preferences for different forms of content moderation. For each piece of misinformative text, we measure preferences using a forced ranking of the content moderation actions that are listed in \autoref{tab:moderation_actions}. 
\end{enumerate}

\begin{longtable}{|p{0.62\textwidth}|r|r|}
\caption{Demographics of participants from experiment}
\label{tab:demographics} \\
\hline
\textbf{Value} & \textbf{Count} & \textbf{Percent} \\
\hline
\endfirsthead

\multicolumn{3}{c}{\tablename\ \thetable{} -- \textit{continued from previous page}} \\
\hline
\textbf{Value} & \textbf{Count} & \textbf{Percent} \\
\hline
\endhead

\hline
\multicolumn{3}{r}{\textit{Continued on next page}} \\
\endfoot

\hline
\endlastfoot

\multicolumn{3}{|l|}{\textbf{Education Level}} \\
\hline
Bachelor’s degree & 139 & 30.96 \\
Some college credit, no degree & 106 & 23.61 \\
Master’s degree & 62 & 13.81 \\
Associate degree & 56 & 12.47 \\
High school graduate or equivalent & 51 & 11.36 \\
Trade/technical/vocational training & 14 & 3.12 \\
Professional degree & 9 & 2.00 \\
Doctorate degree & 8 & 1.78 \\
Some high school, no diploma & 3 & 0.67 \\
Prefer not to say & 1 & 0.22 \\
\hline
\multicolumn{3}{|l|}{\textbf{Ethnicity}} \\
\hline
White/Caucasian & 282 & 62.81 \\
Black/African American & 50 & 11.14 \\
Hispanic, Latino, or Spanish origin & 35 & 7.80 \\
Asian & 31 & 6.90 \\
White/Caucasian, Hispanic, Latino, or Spanish origin & 14 & 3.12 \\
White/Caucasian, Asian & 8 & 1.78 \\
White/Caucasian, Black or African American & 7 & 1.56 \\
Another racial-ethnic group not listed & 5 & 1.11 \\
American Indian/Alaska Native & 3 & 0.67 \\
White/Caucasian, American Indian or Alaska Native & 3 & 0.67 \\
Asian, Hispanic, Latino, or Spanish origin & 2 & 0.45 \\
Black/African American, American Indian or Alaska Native & 2 & 0.45 \\
Black/African American, Hispanic, Latino, or Spanish origin & 2 & 0.45 \\
White/Caucasian, Black/African American, American Indian/Alaska Native & 2 & 0.45 \\
Asian, Prefer not to say & 1 & 0.22 \\
Native Hawaiian or Other Pacific Islander & 1 & 0.22 \\
White/Caucasian, Black/African American, Hispanic, Latino, or Spanish origin & 1 & 0.22 \\
\hline
\multicolumn{3}{|l|}{\textbf{Gender}} \\
\hline
Female & 223 & 49.56 \\
Male & 218 & 48.44 \\
Non-binary & 4 & 0.89 \\
Transgender & 4 & 0.89 \\
Other & 1 & 0.22 \\
\hline
\multicolumn{3}{|l|}{\textbf{Generation}} \\
\hline
Millennial (Age 28–43) & 135 & 30.00 \\
Generation X (Age 44–59) & 128 & 28.44 \\
Baby Boomer (Age 60–80) & 106 & 23.56 \\
Generation Z (Age 21 to 27) & 73 & 16.22 \\
Unknown & 8 & 1.78 \\
\hline
\multicolumn{3}{|l|}{\textbf{Politics}} \\
\hline
Independent & 163 & 36.22 \\
Democrat & 144 & 32.00 \\
Republican & 134 & 29.78 \\
Unsure & 5 & 1.11 \\
Prefer not to say & 2 & 0.44 \\
Something else & 2 & 0.44 \\
\end{longtable}

\subsection{Supplemental Moderation Analysis}
\label{sec:supplemental-moderation}

In \autoref{tab:kw_tests}, we report the results of tests that examine the relationship between moderation preferences and experimentally-assigned author labels. Participants' preferences for removal (Kruskal-Wallis test $\chi^{2}=60.19$, $p<0.001$), no moderation $\chi^{2}=42.46$, $p<0.001$), and contextual labeling ($\chi^{2}=7.41$, $p=0.02$) are measurably affected by author label; preferences toward downranking and providing credibility labels are not measurably affected, although we note that credibility label preferences produce a multiple-comparisons adjusted p-value that is near the threshold for rejecting the null hypothesis. These results suggest at least one group's median rankings among conditions was significantly different from the others when participants ranked removal, no moderation, and contextual labeling. 

To take a closer look at these differences, we considered how specific group differences and the strength of these comparisons by treatment. These results, reported in \autoref{tab:dunns_tests} and \autoref{fig:results_3},  demonstrate a clear relationship between author label and outcomes. Notably, for significant differences seen between ranking of moderation based on treatment, receiving the AI label indicated a greater chance in ranking removal as a better form of moderation and receiving the human or no label indicated a greater chance in ranking no moderation as the better option. For removal, significant differences were observed between AI and no label  (Post-hoc pairwise comparisons using Dunn's test with Bonferroni correction $Z=-6.2$, $p<0.001$) and between AI and human treatments ($Z=-7.14$, $p<0.001$). Similarly, for no moderation, significant differences were observed between AI and no label  ($Z=4.35$, $p<0.001$) and between AI and human treatments ($Z=6.38$, $p<0.001$). For contextual labeling, significant differences were only observed between AI and no label  ($Z=2.71$, $p=0.02$). 

\begin{table} 
  \caption{Tests for users preferences about moderation.}
  \begin{subtable}[t]{.4\textwidth}
  \caption{Kruskal-Wallis test for difference in rank}
  \label{tab:kw_tests}
  \begin{tabular}[t]{lccc}
        \toprule
        Moderation   & Statistic $(\chi^{2})$ & p-value \\ 
        \midrule
        Removal     & $60.19$          & $0.00$  \\ 
        None        & $42.46$          & $0.00$  \\ 
        Downrank    & $0.13$           & $0.94$  \\ 
        Credibility & $5.71$           & $0.06$  \\ 
        Contextual  & $7.41$           & $0.02$  \\ 
        \bottomrule
    \end{tabular}
  \end{subtable} 
    \quad
  \begin{subtable}[t]{.55\textwidth}
  \caption{Dunn's test of direction}
  \label{tab:dunns_tests}
    \begin{tabular}[t]{llcc}
    \toprule
    Moderation  & Comparison    & Statistic $(Z)$ & p-value \\ 
    \midrule
    Removal          & AI-Human   & $-7.14$    & $0.00$ \\
                     & AI-None    & $-6.20$    & $0.00$ \\
                     & Human-None & $0.94$     & $1$    \\

    None    & AI-Human   & $6.38$     & $0.00$ \\
                     & AI-None    & $4.35$     & $0.00$ \\
                     & Human-None & $-2.02$    & $0.13$ \\

    Context & AI-Human   & $1.61$     & $0.32$ \\
                     & AI-None    & $2.71$     & $0.02$ \\
                     & Human-None & $1.10$     & $0.81$ \\
    \bottomrule
    \end{tabular}
  \end{subtable} 
\end{table} 

\subsubsection{Credibility labeling and downranking}

Kruskal-Wallis test for credibility labeling ($\chi^{2}=5.71$, $p=0.06$) and downranking ($\chi^{2}=0.13$, $p=0.94$) did not display significant differences between median rankings of moderation types across conditions. These results suggest that no treatment group's median rankings among conditions was significantly different from the others when participants ranked these two forms of moderation. 

Through this portion of the analysis, we find that \autoref{hyp:removal} is supported. Both removal and no moderation had the most ranks as either best or worst form of moderation. Participants were more likely to rank no moderation as better when receiving the human treatment and removal as better when receiving the AI treatment. Treatment received also changed beliefs about contextual labeling as a form of moderation. Downranking and credibility labeling demonstrated trends in ranking but no significant treatment effects. 

\end{document}